\documentclass[9pt,twocolumn,twoside]{opticajnl}
\journal{opticajournal}
\setboolean{shortarticle}{true}
\setboolean{displaycopyright}{false}
\usepackage{xcolor}
\newcommand{\ii}{\mathrm{i}}
\title{Photonic Simulation of Dirac Fermion Doubling } 
\author[1,2,*]{Stefano Longhi}
\affil[1]{Dipartimento di Fisica, Politecnico di Milano, Piazza L. da Vinci 32, I-20133 Milano, Italy}
\affil[2]{IFISC (UIB-CSIC), Instituto de Fisica Interdisciplinar y Sistemas Complejos - Palma de Mallorca, Spain}
\affil[*]{stefano.longhi@polimi.it}
\begin{abstract}
Fermion doubling is the appearance of additional, low-energy Dirac particles when a Dirac equation is discretized on a lattice; these unphysical copies occur at different points of the Brillouin zone and represent a fundamental issue in lattice field theory. Here we propose an experimentally accessible photonic platform for directly observing this effect. While conventional binary waveguide arrays naturally realize a Wilson-regularized Dirac lattice, a decorated array with detuned auxiliary guides can emulate the naive lattice Dirac model. Under a transverse index gradient, the physical fermion and its doubler give two Landau-Zener beam-splitting events. {\color{black}A controlled departure from the cancellation condition for the auxiliary-mediated and direct couplings produces a nonzero Wilson coefficient and suppresses the ultraviolet event.} Our scheme provides a direct classical-wave visualization of fermion doubling and {\color{black} tunable} Wilson regularization.
\end{abstract}
\begin{document}
\maketitle

{\em Introduction.} The Dirac equation provides the elementary relativistic description of spin-$1/2$ particles and underlies quantum field theories of matter. Dirac-like Hamiltonians also arise in graphene, topological materials, and photonic structures, where they offer a transparent route to relativistic and topological wave dynamics. Photonic simulations of Dirac physics have been developed in a wealth of platforms, including binary waveguide arrays, optical superlattices, photonic graphene, and Dirac metasurfaces \cite{R1,R2,R3,R4,R5,R6,R7,R8,R9,R10,R10b,R10c,R11,R12,R13,R14,R15,R16,R17,R18,R19}. In particular, optical analogues of Zitterbewegung \cite{R1,R2,R5,R13,R14,R16,R19}, Klein tunnelling \cite{R3,R4,R7,R11,R12,R17,R19}, and neutrino oscillations \cite{R9} have been demonstrated, while other realizations addressed random-mass Dirac dynamics \cite{R6} and Dirac masses induced by optical gain and loss \cite{R18}. Landau--Zener and Bloch--Zener dynamics, which provide the key observable in the present work, have likewise been demonstrated in biased binary arrays, synthetic temporal lattices, photonic quantum walks, and orbital-angular-momentum lattices \cite{T1,T1b,T2,T3,T4,T5,T6,T9}. In the relativistic interpretation, the force-induced interband transition is the single-particle counterpart of Schwinger pair creation: a uniform electric field couples the negative- and positive-energy branches of the Dirac spectrum. In the present classical setting, the corresponding Landau--Zener process transfers optical amplitude between the two branches and provides an analogue of the underlying pair-production dynamics \cite{T7,T8}.

In modern quantum field theory, the Dirac equation is often formulated on a discretized spacetime lattice, as in lattice gauge theories \cite{LG1,LG2,LG3}. The grid spacing $a$ acts as an ultraviolet regulator and enables nonperturbative calculations of strongly interacting theories such as quantum chromodynamics \cite{LG1,LG3}. Replacing the momentum $p$ by its central finite-difference form, $p\rightarrow\sin(ka)/a$, correctly reproduces the Dirac Hamiltonian close to $k=0$. However, the sine also vanishes at the Brillouin-zone boundary. In one dimension, the lattice spectrum therefore contains Dirac sectors near both $k=0$ and $k=\pi/a$; in higher dimensions, the number of such species increases exponentially with dimension. 

This {\em fermion-doubling problem} \cite{LG4,LG5} is problematic because the additional unphysical species can alter scattering processes, vacuum structure, and the continuum limit of an interacting quantum field theory.
A standard solution is to supplement the naive lattice Dirac Hamiltonian by a discrete Laplacian multiplied by the Dirac mass matrix, leading to Wilson fermions \cite{LG6,LG7}. A brief pedagogical discussion of fermion doubling is provided in the Supplemental document. In momentum space, the Wilson term is proportional to $r[1-\cos(ka)]$, where $a$ is the spatial quantization scale (lattice period) and $k$ the lattice momentum. It is quadratic near $k=0$, preserving the desired long-wavelength Dirac dynamics, but adds a mass $2r$ to the unwanted zone-edge fermion. The doubler consequently becomes heavy and decouples at low energy. Beyond lattice gauge theory, analogues of Wilson fermions have emerged in condensed-matter, ultracold-atom, quantum-simulation, and classical-wave systems \cite{LG8,LG8bis,LG9,LG10,LG12,LG13}.
Interestingly, photonic lattice models embody an analogous spatial discretization in a directly accessible classical setting. In standard binary-waveguide realizations, the coupling structure generally generates a nonzero Wilson term, so that the doubled sector is strongly gapped and not directly observable. 

In this Letter, we introduce a photonic platform for the direct visualization of fermion doubling and its controlled removal. A decorated waveguide lattice realizes the naive lattice Dirac equation through static coupling and detuning engineering, without resorting to synthetic gauge fields or longitudinal Floquet modulation. {\color{black}Previous photonic Bloch--Zener studies demonstrate force-driven interband transfer \cite{T2,T4,T5}, whereas Wilson-fermion simulators realize momentum-dependent masses and related topological phenomena \cite{LG8,LG9,LG12}. To our knowledge, neither class of platform has provided a direct real-space visualization of the two equal-mass sectors of the naive Dirac lattice and of their selective Wilson removal. Two off-resonant, translation-invariant auxiliary paths, repeated in every unit cell, generate the two oppositely signed directed couplings of the entire finite-difference lattice. Together with the primary coupling, their detunings permit a comparison between a doubled lattice and a Wilson-regularized reference with matched physical mass and velocity. Other photonic routes to engineered hopping phases employ synthetic Peierls phases or longitudinal Floquet modulation \cite{R20,T4}. Local coupling-sign inversion using a detuned ancillary waveguide was demonstrated  in Ref. \cite{R21}; it embodies the same sign-control principle, but did not address a translation-invariant naive Dirac lattice, fermion doubling, or its force-driven dynamical signature.} Under a transverse gradient, the two Dirac sectors produce distinct Landau--Zener beam-splitting events; {\color{black}a controlled departure from the cancellation condition yields a nonzero Wilson coefficient and suppresses the ultraviolet event.} The proposal therefore provides a real-space classical-wave visualization of a lattice-scale mechanism that is central to the regularization of relativistic quantum fields.\\

\begin{figure}[t]
\centering
\IfFileExists{Fig1.png}{\includegraphics[width=\linewidth]{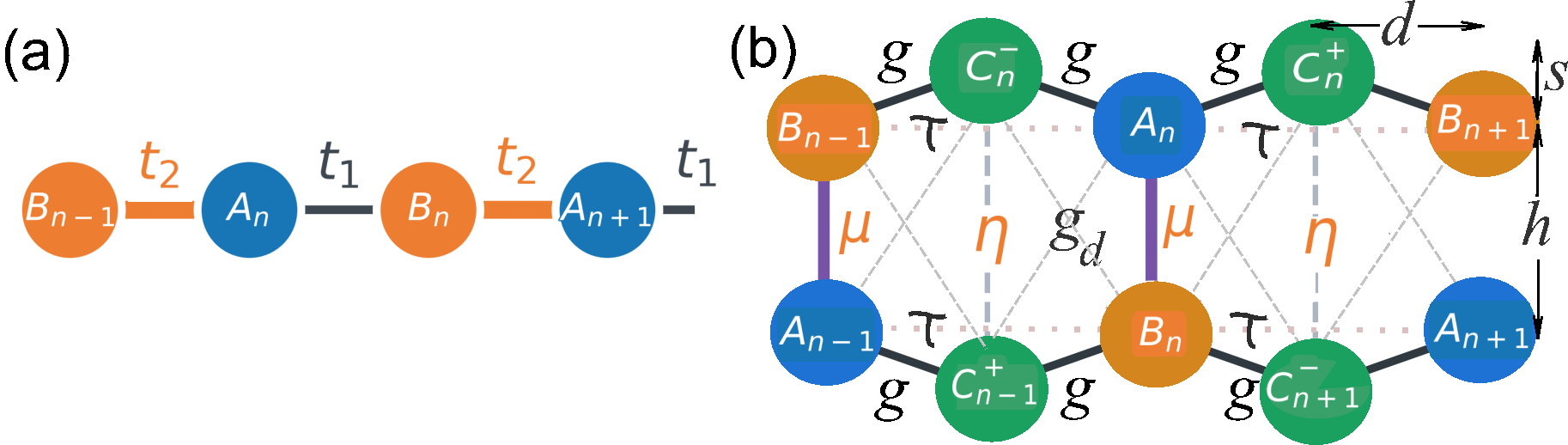}}{\fbox{\parbox[c][2.8cm][c]{0.90\linewidth}{\centering Placeholder for the four-band spectra.}}}
\caption{ \small Photonic lattices for Wilson--Dirac dynamics.
(a) Ordinary binary SSH waveguide array with alternating positive intracell and intercell couplings $t_1$ and $t_2$. Near the Brillouin-zone edge, this lattice realizes a Wilson--Dirac Hamiltonian, with the intercell coupling providing both the Dirac velocity and the Wilson term. 
(b) Outward-displaced two-row zig-zag decorated lattice. The primary guides $A_n$ and $B_n$ are shown in blue and orange, respectively, whereas the green guides $C_{n}^{\pm}$ are off-resonant auxiliaries with detunings $\Delta_\pm$.
}
\label{fig:lattices}
\end{figure}

{\em SSH lattice as a Wilson--Dirac model.} Before introducing the decorated lattice, it is useful to recall that standard binary waveguide lattices, such as the SSH chain, already provide a simple realization of a Wilson-regularized Dirac Hamiltonian. Let $t_1$ and $t_2$ denote the intracell and intercell couplings of the SSH chain, respectively [Fig.1(a)]. The Bloch Hamiltonian is
\begin{equation}
H_{\rm SSH}(k)=
\left(\begin{array}{cc}
0&t_1+t_2\exp(\ii ka)\\
t_1+t_2\exp(-\ii ka)&0
\end{array}\right).
\label{eq:SSH}
\end{equation}
Measuring the momentum from the Brillouin-zone edge, $q=ka-\pi$, and introducing the mass parameter
\begin{equation}
m=t_1-t_2,
\label{eq:sshmass}
\end{equation}
the Hamiltonian can be written as
\begin{equation}
H_{\rm SSH}(q)=t_2\sin q\,\sigma_y+
\left\{m+t_2[1-\cos q]\right\}\sigma_x.
\label{eq:SSHWilson}
\end{equation}
Equation~(\ref{eq:SSHWilson}) has precisely the one-dimensional Wilson--Dirac form, with Dirac velocity and Wilson coefficient
\begin{equation}
v=r=t_2.
\label{eq:SSHr}
\end{equation}
The physical Dirac sector at $q=0$ has mass $m=t_1-t_2$, whereas the second sector at $q=\pi$ has mass $m+2r=t_1+t_2$. Thus, close to $t_1\simeq t_2$, the desired Dirac particle is light while the doubler is strongly gapped. This explains why fermion doubling is not directly apparent in conventional binary waveguide arrays: their coupling structure realizes a Wilson-regularized, rather than a naive, lattice Dirac model. The conclusion is not peculiar to chiral SSH lattices. In the Rice--Mele extension, a staggered propagation-constant detuning adds $\Delta\sigma_z$ to Eq.~(\ref{eq:SSHWilson}), while the Wilson contribution remains unchanged; the two half-gaps become $\sqrt{m^2+\Delta^2}$ and $\sqrt{(m+2t_2)^2+\Delta^2}$. {\color{black}Moreover, in the SSH and Rice--Mele lattices the intercell coupling fixes the Wilson coefficient together with the Dirac velocity. The decorated lattice introduced below supplies the additional coupling control needed to cancel this coefficient while retaining a finite velocity.}\\

\begin{figure}[t]
\centering
\IfFileExists{Fig2.png}{\includegraphics[width=\linewidth]{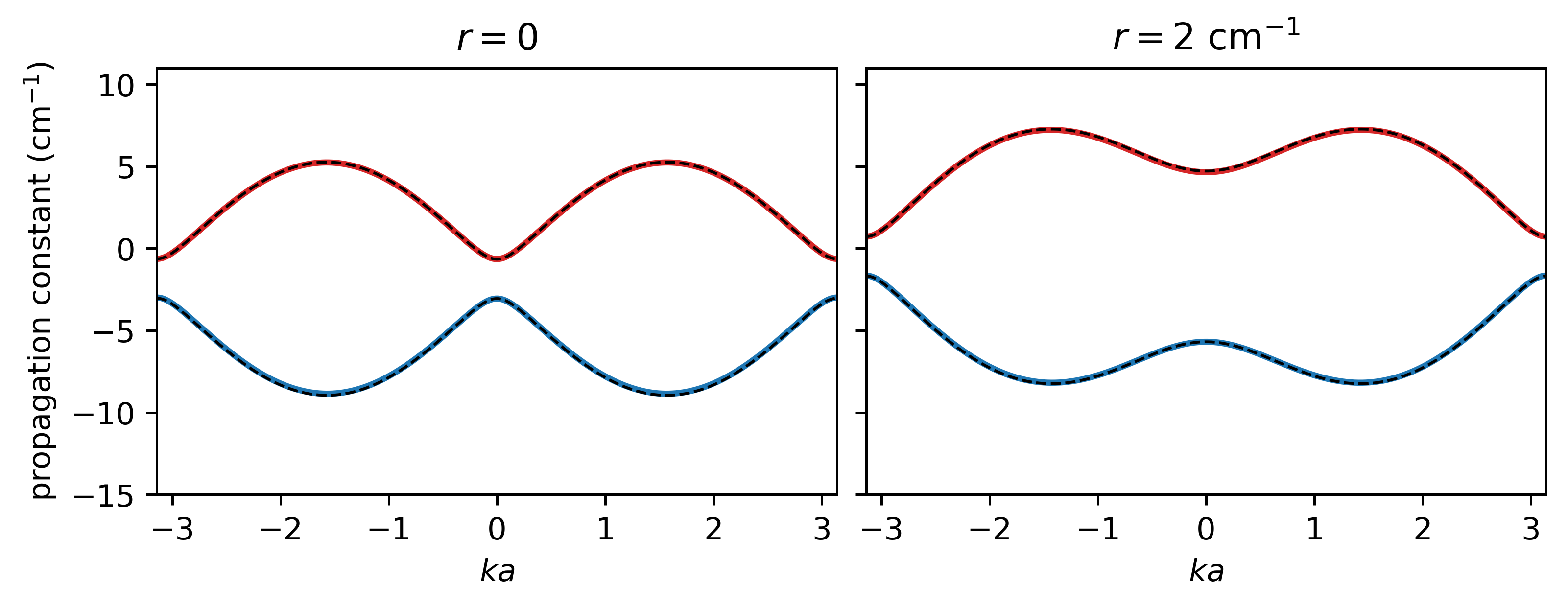}}{\fbox{\parbox[c][4.2cm][c]{0.90\linewidth}{\centering Placeholder for the band comparison.}}}
\caption{\small Central-band dispersion of the zig-zag decorated lattice. Solid curves: exact four-guide model; dashed curves: effective binary model. Both panels have $v=-7~{\rm cm}^{-1}$ and $m=1.20~{\rm cm}^{-1}$. {\color{black}(a) $\Delta_+=813.66~{\rm cm}^{-1}$ and $\Delta_-=-1397.75~{\rm cm}^{-1}$, corresponding to $r=0$; (b) $\Delta_+=961.55~{\rm cm}^{-1}$ and $\Delta_-=-1105.59~{\rm cm}^{-1}$, corresponding to $r=2.00~{\rm cm}^{-1}$.} The physical and ultraviolet crossings are at $ka=\pm\pi$ and $ka=0$, respectively.}
\label{fig:bands}
\end{figure}

{\em Decorated binary lattice.} We consider the two-row zig-zag waveguide lattice of Fig.~1(b), where primary guides $A_n$ and $B_n$ are coupled through outward-displaced and detuned auxiliary guides $C_{n}^{\pm}$. The primary--auxiliary coupling is $g$, the primary rung coupling is $\mu$, the auxiliary rung coupling is $\eta$, and $g_{\rm d}$ and $\tau$ denote the residual diagonal and direct intercell primary couplings. All bare couplings are positive and are estimated from a distance-dependent law $C(\rho)$; $\Delta_\pm$ are the auxiliary-guide detunings (see Supplemental Material). {\color{black}In the zig-zag geometry, $g=C(\sqrt{d^2+s^2})$, rather than the coupling at the horizontal offset $d$ alone.} The outward displacement permits $\eta,g_{\rm d}\ll\mu\lesssim g$, improving the accuracy of the effective binary description without using negative evanescent couplings.
A transverse gradient field $V_n=-Fn$ can also be applied, e.g. by waveguide axis bending \cite{T2}. Light propagation in the lattice is described by standard coupled-mode equations.
In the off-resonant regime $|\Delta_\pm|\gg g,\mu,\eta,g_{\rm d},\tau$ and provided $F\ll|\Delta_\pm|$, adiabatic elimination of the auxiliary amplitudes yields an effective two-band (binary) lattice (see the Supplemental Material for technical details)
\begin{eqnarray}
\ii\frac{d a_n}{dz}&=&(\epsilon+V_n)a_n
+J(a_{n+1}+a_{n-1})\nonumber\\
&&+\mu_{\rm eff}b_n+\kappa_+b_{n+1}
+\kappa_-b_{n-1},\nonumber\\
\ii\frac{d b_n}{dz}&=&(\epsilon+V_n)b_n
+J(b_{n+1}+b_{n-1})\nonumber\\
&&+\mu_{\rm eff}a_n+\kappa_+a_{n-1}
+\kappa_-a_{n+1}.
\label{eq:effectiveCM}
\end{eqnarray}
where
\begin{eqnarray}
\epsilon&=&-(g^2+g_{\rm d}^2)
\left(\frac{1}{\Delta_+}+\frac{1}{\Delta_-}\right), \nonumber \\
J & = & -gg_{\rm d}\left(\frac{1}{\Delta_+}+\frac{1}{\Delta_-}\right),\nonumber\\
\mu_{\rm eff}&=&\mu-2gg_{\rm d}
\left(\frac{1}{\Delta_+}+\frac{1}{\Delta_-}\right),\nonumber\\
\kappa_+&=&\tau-\left(\frac{g^2}{\Delta_+}
+\frac{g_{\rm d}^2}{\Delta_-}\right),\qquad
\kappa_-=\tau-\left(\frac{g_{\rm d}^2}{\Delta_+}
+\frac{g^2}{\Delta_-}\right).
\label{eq:effectiveparameters}
\end{eqnarray}
%
For $V_n=0$, Eq.~(\ref{eq:effectiveCM}) sustains two minibands,
\begin{equation}
\beta_\pm(k)=\epsilon+2J\cos(ka)\pm|h(k)|,
\;\;\;
h(k)=\mu_{\rm eff}+\kappa_+e^{\ii ka}+\kappa_-e^{-\ii ka},
\label{eq:bands}
\end{equation}
where $a$ is the transverse period. 
{\color{black}The scalar contribution $d_0(k)=\epsilon+2J\cos(ka)$ cannot be removed by a global phase transformation because it retains a residual momentum dependence. It shifts the centres of the two Dirac sectors by $4J$ and adds a common contribution to their group velocities, while leaving the band eigenvectors and the local interband gaps unchanged. Thus, it does not modify the Dirac spinor sector or the local Landau--Zener exponent, but it is retained in the full calculations. For the off-resonant parameter regime considered below, this residual scalar dispersion is nevertheless small compared with the central-band energy scales.}
Figure~\ref{fig:bands} compares these effective dispersion curves with the two central bands of the exact four-guide model; the remote auxiliary bands are reported in the Supplemental document. {\color{black}For the two numerical working points of Fig.~\ref{fig:bands}, $(\epsilon,J)=(-1.85,-5.14\times10^{-3})~{\rm cm}^{-1}$ in the naive lattice and $(-0.49,-2.24\times10^{-3})~{\rm cm}^{-1}$ in the Wilson reference. The different values of $\epsilon$ merely set the propagation-constant origin of the two independently fabricated devices. The residual common scalar dispersion, including the sector-centre offset $4J$, is small on the scale of the central-band gaps, as is also apparent from the agreement of the solid and dashed curves.}
Let
\begin{equation}
v=\kappa_+-\kappa_-,
\qquad
r=\kappa_++\kappa_-,
\qquad
m=\mu_{\rm eff}-r.
\label{eq:Wilsonparameters}
\end{equation}
{\color{black}Here $v$ has the dimensions of a propagation constant; the corresponding physical Dirac velocity is $v_{\rm D}=av$.}
Near the Brillouin-zone edge, $q=ka-\pi$, the nontrivial part of the effective Hamiltonian reads
\begin{equation}
H_{\rm D}(q)=v\sin q\,\sigma_y+
\left\{m+r[1-\cos q]\right\}\sigma_x.
\label{eq:Wilson}
\end{equation}
The physical sector at $q=0$ has signed mass $m$ and gap $2|m|$, whereas the ultraviolet sector at $q=\pm\pi$ has signed mass $m+2r$ and gap $2|m+2r|$. {\color{black}Thus, $r$ is the Wilson coefficient; it increases the ultraviolet gap in the parameter range $|m+2r|>|m|$.}
The direct coupling $\tau$ contributes equally to the two directed couplings. It leaves $v$ unchanged, but shifts the Wilson coefficient to
\begin{equation}
r=2\tau-(g^2+g_{\rm d}^2)
\left(\frac{1}{\Delta_+}+\frac{1}{\Delta_-}\right).
\label{eq:tauWilson}
\end{equation}
The fermion-doubled $r=0$ limit is obtained for opposite detunings of unequal magnitude satisfying
\begin{equation}
\frac{1}{\Delta_+}+\frac{1}{\Delta_-}=
\frac{2\tau}{g^2+g_{\rm d}^2}.
\label{eq:naivecouplings}
\end{equation}
This condition cancels the direct intercell coupling by the auxiliary-mediated paths. {\color{black}A controlled departure from this cancellation condition gives $r\neq0$ and the Wilson reference.}\\

{\em Landau--Zener signature of fermion doubling.} A clear dynamical signature of fermion doubling is obtained from beam propagation under a constant transverse gradient. The gradient, $V_n=-Fn$, drives the Bloch momentum according to $k(z)a=k(0)a+Fz$ and induces Bloch--Zener dynamics \cite{T2}. During one Bloch cycle, a wave packet encounters the ultraviolet avoided crossing at $q=\pm\pi$ and the physical one at $q=0$. In the reduced Dirac description, the corresponding Landau--Zener probabilities are  
\begin{equation}
P_{\rm phys}\simeq\exp\left(-\frac{\pi m^2}{|vF|}\right),\qquad
P_{\rm UV}\simeq\exp\left[-\frac{\pi(m+2r)^2}{|vF|}\right].
\label{eq:LZ}
\end{equation}
Here $P_{\rm phys}$ refers to $q=0$ and $P_{\rm UV}$ to the single zone-boundary crossing $q=\pm\pi$. In a second-quantized interpretation, this interband process is the field-induced promotion from the negative- to the positive-energy branch, namely the elementary process underlying Schwinger pair creation. Fermion doubling would then introduce an additional ultraviolet creation channel. In the classical lattice it is optical interband transfer, observed as beam splitting because the minibands have different group velocities away from an avoided crossing.

\begin{figure}[t]
\centering
\IfFileExists{Fig3.png}{\includegraphics[width=\linewidth]{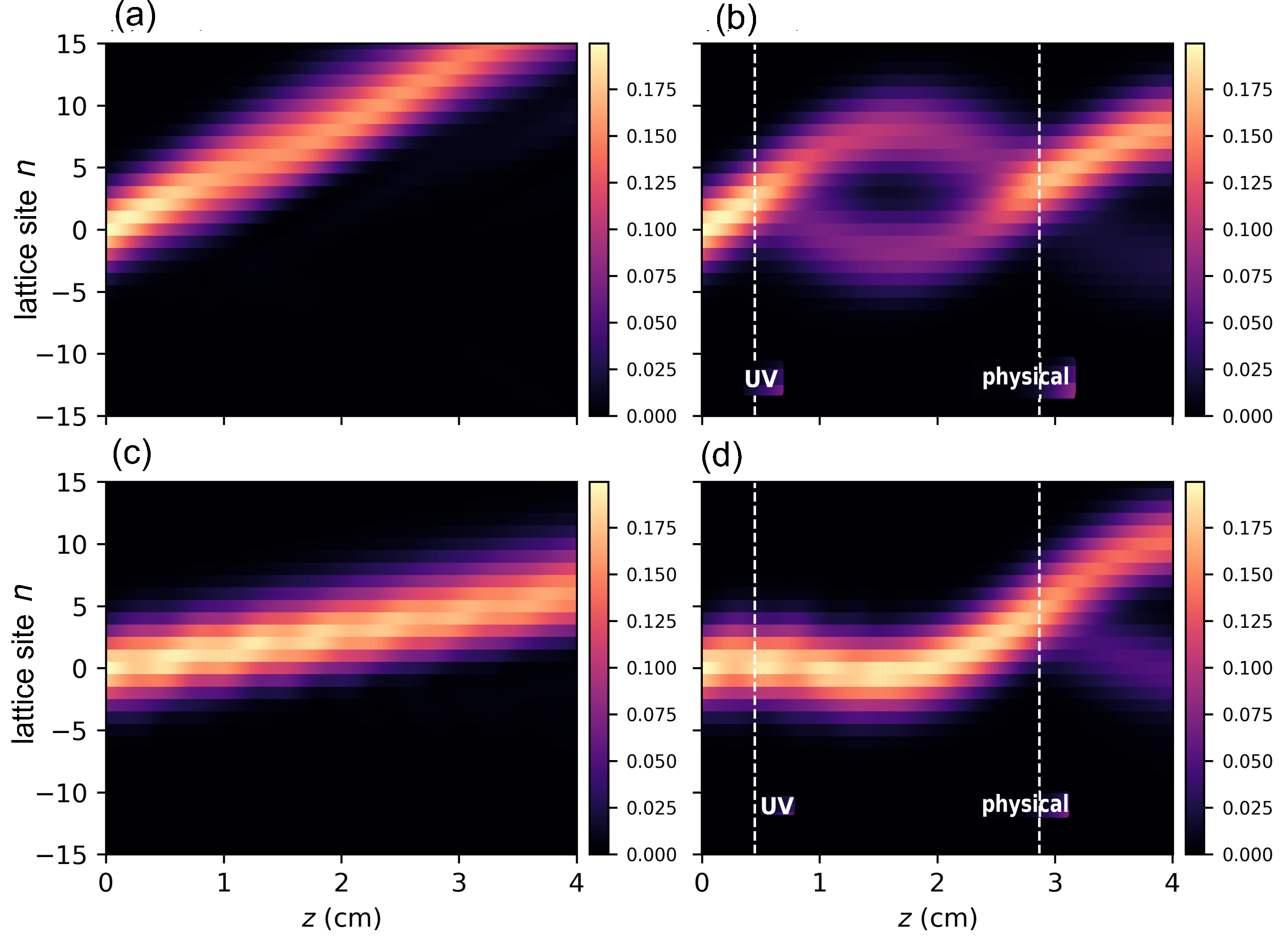}}{\fbox{\parbox[c][5.2cm][c]{0.90\linewidth}{\centering Placeholder for force-driven beam dynamics.}}}
\caption{\small Beam dynamics in the zig-zag decorated lattice. A lower-central-band Gaussian packet ($\sigma=2$, $k_0a=-0.585$) is propagated in the full four-guide model on an 81-cell lattice with open boundaries. Input power is unity and intensity is summed over the four guides in each cell. Left: $F=0$; right: $F=1.30~{\rm cm}^{-1}$, with dashed lines marking the crossings. (a),(b) $r=0$; (c),(d) Wilson reference, $r=2.00~{\rm cm}^{-1}$. {\color{black}The Wilson mass suppresses the ultraviolet event while retaining the physical transition.}}
\label{fig:zener}
\end{figure}

For $r=0$, the two gaps and tunnelling probabilities are equal within the two-band description, yielding two comparable splitting events. For $r\neq0$, the Wilson term increases the ultraviolet gap in the present parameter range and exponentially suppresses the ultraviolet transition, while leaving the physical crossing nearly unchanged. The two-event versus one-event contrast is therefore the direct dynamical signature of fermion doubling and its Wilson regularization.
Figure~\ref{fig:zener} shows full four-guide simulations for a tilted Gaussian wave packet prepared in the lower central band ($\sigma=2$, $k_0a=-0.585$); details of the input state and geometrical designs are given in the Supplemental Material. The two simulations are separately optimized static geometries with $v=-7~{\rm cm}^{-1}$ and $m=1.20~{\rm cm}^{-1}$. 
{\color{black}Their exact physical gaps are $2.36$ and $2.38~{\rm cm}^{-1}$, while the ultraviolet gaps are $2.41$ and $10.33~{\rm cm}^{-1}$ for $r=0$ and $r=2.00~{\rm cm}^{-1}$, respectively.} {\color{black}The propagation maps are obtained from the complete four-guide model and therefore retain the residual scalar dispersion, as well as the finite auxiliary-guide coupling and population.}
For $F=1.30~{\rm cm}^{-1}$, the crossings occur at $z_{\rm UV}=0.45~{\rm cm}$ and $z_{\rm phys}=2.87~{\rm cm}$. The undriven maps show ordinary dispersion; under the force, the naive lattice displays both splitting events, whereas the Wilson reference suppresses the ultraviolet one. {\color{black}At the relevant crossings the auxiliary-guide fraction does not exceed $1.44\%$ in the naive lattice and $1.36\%$ in the Wilson reference; during propagation it remains below $1.8\%$ in both cases.} The Supplemental Material also reports the experimentally simpler $A$-sublattice launch, whose multiband input produces background beating but retains the qualitative contrast.\\

{\em Conclusions.} We have proposed a static photonic platform for the direct visualization of fermion doubling in a lattice Dirac model. Fermion doubling, namely the emergence of an additional Dirac sector at the Brillouin-zone boundary, is a basic consequence of the naive discretization of relativistic fermions. Whereas ordinary binary waveguide arrays naturally include a Wilson correction and therefore suppress the doubler, the proposed zig-zag decorated lattice uses oppositely detuned auxiliary guides to realize the naive model with positive bare evanescent couplings only. A transverse gradient converts the two Dirac sectors into two beam-splitting events; {\color{black}a separate design that departs from the cancellation condition yields a nonzero Wilson coefficient and selectively removes the ultraviolet event.}
Beyond photonics, the scheme offers an accessible classical-wave setting for visualizing central concepts of lattice field theory and their dynamical consequences.\\		
\\
{\textbf {Funding}.} Spanish State Research Agency, through the
Maria de Maeztu project CEX2021-001164-M, funded by
MICIU/AEI/10.13039/501100011033.\\
\\
{\textbf {Disclosures}.} The author declares no conflicts of interest.\\
\\
{\textbf {Data availability}.} Data underlying the results presented in this paper are not publicly available at this time but may be obtained from the author upon reasonable request.\\
\\
{\bf Supplemental document}. See Supplemental document for supporting content.

\newpage

\begingroup
\small
\noindent\textbf{References with full titles}\par\medskip

\begin{enumerate}

\item X.~Zhang, ``Observing Zitterbewegung for photons near the Dirac point of a two-dimensional photonic crystal,'' \emph{Phys. Rev. Lett.} \textbf{100}, 113903 (2008).

\item S.~Longhi, ``Photonic analogue of Zitterbewegung in binary waveguide arrays,'' \emph{Opt. Lett.} \textbf{35}, 235--237 (2010).

\item S.~Longhi, ``Klein tunneling in binary photonic superlattices,'' \emph{Phys. Rev. B} \textbf{81}, 075102 (2010).

\item O.~Bahat-Treidel, O.~Peleg, M.~Grobman, N.~Shapira, and M.~Segev, ``Klein tunneling in deformed honeycomb lattices,'' \emph{Phys. Rev. Lett.} \textbf{104}, 063901 (2010).

\item F.~Dreisow, M.~Heinrich, R.~Keil, A.~T\"unnermann, S.~Nolte, S.~Longhi, and A.~Szameit, ``Classical simulation of relativistic Zitterbewegung in photonic lattices,'' \emph{Phys. Rev. Lett.} \textbf{105}, 143902 (2010).

\item S.~Longhi, ``Classical simulation of relativistic quantum mechanics in periodic optical structures,'' \emph{Appl. Phys. B} \textbf{104}, 453--468 (2011).

\item F.~Dreisow, R.~Keil, A.~T\"unnermann, S.~Nolte, S.~Longhi, and A.~Szameit, ``Klein tunneling of light in waveguide superlattices,'' \emph{Europhys. Lett.} \textbf{97}, 10008 (2012).

\item R.~Keil, J.~M.~Zeuner, F.~Dreisow, M.~Heinrich, A.~T\"unnermann, S.~Nolte, and A.~Szameit, ``The random mass Dirac model and long-range correlations on an integrated optical platform,'' \emph{Nat. Commun.} \textbf{4}, 1368 (2013).

\item A.~Marini, S.~Longhi, and F.~Biancalana, ``Optical simulation of neutrino oscillations in binary waveguide arrays,'' \emph{Phys. Rev. Lett.} \textbf{113}, 150401 (2014).

\item T.~X.~Tran, S.~Longhi, and F.~Biancalana, ``Optical analogue of relativistic Dirac solitons in binary waveguide arrays,'' \emph{Ann. Phys.} \textbf{340}, 179--187 (2014).

\item T.~X.~Tran, X.~N.~Nguyen, and F.~Biancalana, ``Dirac solitons in square binary waveguide lattices,'' \emph{Phys. Rev. A} \textbf{91}, 023814 (2015).

\item T.~X.~Tran and F.~Biancalana, ``Linear and nonlinear photonic Jackiw--Rebbi states in interfaced binary waveguide arrays,'' \emph{Phys. Rev. A} \textbf{96}, 013831 (2017).

\item L.~Sun, J.~Gao, and X.~Yang, ``Klein tunneling near the Dirac points in metal-dielectric multilayer metamaterials,'' \emph{Sci. Rep.} \textbf{7}, 9678 (2017).

\item Z.~Zhang, Y.~Feng, F.~Li, S.~Koniakhin, C.~Li, F.~Liu, Y.~Zhang, M.~Xiao, G.~Malpuech, and D.~Solnyshkov, ``Angular-dependent Klein tunneling in photonic graphene,'' \emph{Phys. Rev. Lett.} \textbf{129}, 233901 (2022).

\item S.~Lovett, P.~M.~Walker, A.~Osipov, A.~Yulin, P.~U.~Naik, C.~E.~Whittaker, I.~A.~Shelykh, M.~S.~Skolnick, and D.~N.~Krizhanovskii, ``Observation of Zitterbewegung in photonic microcavities,'' \emph{Light Sci. Appl.} \textbf{12}, 126 (2023).

\item K.~Zhan, T.~Zhao, Q.~Chen, Q.~Zhang, and X.~Kang, ``Controllable optical Zitterbewegung in $\mathcal{PT}$-symmetric photonic lattices,'' \emph{Appl. Phys. Lett.} \textbf{123}, 191107 (2023).

\item S.~Kiriushechkina, A.~Vakulenko, D.~A.~Smirnova, S.~Guddala, Y.~Kawaguchi, F.~Komissarenko, M.~Allen, J.~Allen, and A.~B.~Khanikaev, ``Spin-dependent properties of optical modes guided by adiabatic trapping potentials in photonic Dirac metasurfaces,'' \emph{Nat. Nanotechnol.} \textbf{18}, 686--692 (2023).

\item K.~Zhan, Q.~Chen, Q.~Zhang, T.~Zhao, H.~Qin, H.~He, and G.~Yao, ``Optical Zitterbewegung effect in arrays of helical waveguides,'' \emph{Nanophotonics} \textbf{13}, 4267--4273 (2024).

\item K.~Nakatsugawa and X.~Hu, ``Massive Klein tunneling in topological photonic crystals,'' \emph{Opt. Continuum} \textbf{3}, 513--526 (2024).

\item L.~Yu, H.~Xue, R.~Guo, E.~A.~Chan, Y.~Y.~Terh, C.~Soci, B.~Zhang, and Y.~D.~Chong, ``Dirac mass induced by optical gain and loss,'' \emph{Nature} \textbf{632}, 63--68 (2024).

\item K.~Zhan, H.~Qin, H.~He, G.~Yao, Y.~Jiang, and R.~Zhang, ``Symmetric Zitterbewegung effect and symmetric Klein tunneling in optical mesh lattices,'' \emph{Chaos, Solitons \& Fractals} \textbf{200}, 117146 (2025).

\item H.~Trompeter, W.~Krolikowski, D.~N.~Neshev, A.~S.~Desyatnikov, A.~A.~Sukhorukov, Y.~S.~Kivshar, T.~Pertsch, U.~Peschel, and F.~Lederer, ``Bloch oscillations and Zener tunneling in two-dimensional photonic lattices,'' \emph{Phys. Rev. Lett.} \textbf{96}, 053903 (2006).

\item
S.~Longhi,`` Optical Bloch Oscillations and Zener Tunneling with Nonclassical Light``,
\emph{Phys. Rev. Lett.} \textbf{101}, 193902 (2008).

\item F.~Dreisow, A.~Szameit, M.~Heinrich, T.~Pertsch, S.~Nolte, A.~T\"unnermann, and S.~Longhi, ``Bloch--Zener oscillations in binary superlattices,'' \emph{Phys. Rev. Lett.} \textbf{102}, 076802 (2009).

\item Y.~Sun, D.~Leykam, S.~Nenni, D.~Song, H.~Chen, Y.~D.~Chong, and Z.~Chen, ``Observation of valley Landau--Zener--Bloch oscillations and pseudospin imbalance in photonic graphene,'' \emph{Phys. Rev. Lett.} \textbf{121}, 033904 (2018).

\item S.~Wang, C.~Qin, L.~Zhao, H.~Ye, S.~Longhi, P.~Lu, and B.~Wang, ``Photonic Floquet Landau--Zener tunneling and temporal beam splitters,'' \emph{Sci. Adv.} \textbf{9}, eadh0415 (2023).

\item A.~D'Errico, R.~Barboza, R.~Tudor, A.~Dauphin, P.~Massignan, L.~Marrucci, and F.~Cardano, ``Bloch--Landau--Zener dynamics induced by a synthetic field in a photonic quantum walk,'' \emph{APL Photon.} \textbf{6}, 020802 (2021).

\item C.-X.~Zhu, X.~Zhou, G.-C.~Guo, and Z.-W.~Zhou, ``Sawtooth lattice in a photonic orbital-angular-momentum simulation system,'' \emph{Phys. Rev. A} \textbf{108}, 043507 (2023).

\item  L.~Zhao, S.~Wang, C.~Qin, B.~Wang, H.~Ye, W.~Liu, S.~Longhi, and P.~Lu, ``Real-time measurement of non-Hermitian Landau--Zener tunneling near band crossings,'' \emph{Adv. Photon.} \textbf{7}, 036002 (2025).

\item S.~Longhi, ``Field-induced decay of the quantum vacuum: Visualizing pair production in a classical photonic system,'' \emph{Phys. Rev. A} \textbf{81}, 022118 (2010).

\item F.~Dreisow, S.~Longhi, S.~Nolte, A.~T\"unnermann, and A.~Szameit, ``Vacuum instability and pair production in an optical setting,'' \emph{Phys. Rev. Lett.} \textbf{109}, 110401 (2012).

\item K.~G.~Wilson, ``Confinement of quarks,'' \emph{Phys. Rev. D} \textbf{10}, 2445--2459 (1974).

\item J.~Kogut and L.~Susskind, ``Hamiltonian formulation of Wilson's lattice gauge theories,'' \emph{Phys. Rev. D} \textbf{11}, 395--408 (1975).

\item J.~B.~Kogut, ``An introduction to lattice gauge theory and spin systems,'' \emph{Rev. Mod. Phys.} \textbf{51}, 659--713 (1979).

\item L.~Susskind, ``Lattice fermions,'' \emph{Phys. Rev. D} \textbf{16}, 3031--3039 (1977).

\item H.~B.~Nielsen and M.~Ninomiya, ``Absence of neutrinos on a lattice: (I). Proof by homotopy theory,'' \emph{Nucl. Phys. B} \textbf{185}, 20--40 (1981).

\item K.~G.~Wilson, ``New phenomena in subnuclear physics,'' in \emph{Proceedings of the 1975 International School of Subnuclear Physics}, Erice, Sicily, edited by A.~Zichichi (Plenum Press, New York, 1977), p.~69.

\item B.~E.~Baaquie, ``Lattice gauge theory: Hamiltonian, Wilson fermions, and action,'' \emph{Phys. Rev. D} \textbf{33}, 2367--2379 (1986).

\item A.~Bermudez, L.~Mazza, M.~Rizzi, N.~Goldman, M.~Lewenstein, and M.~A.~Martin-Delgado, ``Wilson fermions and axion electrodynamics in optical lattices,'' \emph{Phys. Rev. Lett.} \textbf{105}, 190404 (2010).

\item B.~Messias~de~Resende, F.~Crasto~de~Lima, R.~H.~Miwa, E.~Vernek, and
G.~J.~Ferreira,
``Confinement and fermion doubling problem in Dirac-like Hamiltonians,''
\emph{Phys. Rev. B} \textbf{96}, 161113(R) (2017).

\item Y.~Kuno, I.~Ichinose, and Y.~Takahashi, ``Generalized lattice Wilson--Dirac fermions in (1+1) dimensions for atomic quantum simulation and topological phases,'' \emph{Sci. Rep.} \textbf{8}, 10699 (2018).

\item T.~V.~Zache, F.~Hebenstreit, F.~Jendrzejewski, M.~K.~Oberthaler, J.~Berges, and P.~Hauke, ``Quantum simulation of lattice gauge theories using Wilson fermions,'' \emph{Quantum Sci. Technol.} \textbf{3}, 034010 (2018).


\item H.~Yang, L.~Song, Y.~Cao, and P.~Yan, ``Realization of Wilson fermions in topolectrical circuits,'' \emph{Commun. Phys.} \textbf{6}, 211 (2023).

\item A.~Don\'is~Vela and C.~W.~J.~Beenakker, ``Single-cone Dirac edge states on a lattice,'' \emph{J. Phys. A: Math. Theor.} \textbf{58}, 105302 (2025).

\item 
S.~Mukherjee, M.~Di~Liberto, P.~\"Ohberg, R.~R.~Thomson, and N.~Goldman, ``Experimental observation of Aharonov--Bohm cages in photonic lattices,''
\emph{Phys. Rev. Lett.} \textbf{121}, 075502 (2018).

{\color{black}
\item R.~Keil, C.~Poli, M.~Heinrich, J.~Arkinstall, G.~Weihs, H.~Schomerus, and A.~Szameit, ``Universal sign control of coupling in tight-binding lattices,'' \emph{Phys. Rev. Lett.} \textbf{116}, 213901 (2016).
}
\end{enumerate}
\endgroup

\end{document}